\documentclass[]{pasj02} 
\usepackage[switch,mathlines]{lineno} 
\usepackage{natbib}
\usepackage{booktabs}
\usepackage[caption=false]{subfig}
\usepackage{url}

\jyear{2026}
\volume{78}
\Issue{6}
\Received{2026/06/11}
\Accepted{2026/09/30}
\Published{2026/11/03}
\doi{psag150}

\begin{document} 

\title{Short-duration flares on T Tauri stars detected with Kiso Tomo-e Gozen at a 1-second cadence}

\author{
    Shodai \textsc{Nezu},
        \altaffilmark{1}
        \orcid{0009-0005-9085-9840}
        \email{snezu@ioa.s.u-tokyo.ac.jp} 
    Naoto \textsc{Kobayashi},
        \altaffilmark{1,2,3}
        \orcid{0000-0003-4578-2619}
    Yuu \textsc{Niino},
        \altaffilmark{1,2}
        \orcid{0000-0001-5322-5076}
    Satoshi \textsc{Takita},
        \altaffilmark{1}
        \orcid{0009-0007-4821-5827}
    Shigeyuki \textsc{Sako},
        \altaffilmark{1,3,4,5,6}
        \orcid{0000-0002-8792-2205}
    Sohei \textsc{Kondo},
        \altaffilmark{2}
    Yuki \textsc{Mori},
        \altaffilmark{2}
    and Hidenori \textsc{Takahashi}
        \altaffilmark{2}
}
\altaffiltext{1}{Institute of Astronomy, Graduate School of Science, The University of Tokyo, 2-21-1 Osawa, Mitaka, Tokyo 181-0015, Japan}
\altaffiltext{2}{Kiso Observatory, Institute of Astronomy, Graduate School of Science, The University of Tokyo, 10762-30 Mitake, Kiso-machi, Kiso-gun, Nagano 397-0101, Japan}
\altaffiltext{3}{UTokyo Organization for Planetary Space Science, The University of Tokyo, 7-3-1 Hongo, Bunkyo-ku, Tokyo 113-0033, Japan}
\altaffiltext{4}{Collaborative Research Organization for Space Science and Technology, The University of Tokyo, 7-3-1 Hongo, Bunkyo-ku, Tokyo 113-0033, Japan}
\altaffiltext{5}{Research Center for the Early Universe, Graduate School of Science, The University of Tokyo, 7-3-1 Hongo, Bunkyo-ku, Tokyo
113-0033, Japan}
\altaffiltext{6}{Next-generation Neutrino Science and Multi-messenger Astronomy Organization, The University of Tokyo, 5-1-5 Kashiwanoha, Kashiwa, Chiba 277-8582, Japan}



\maketitle

\begin{abstract}
    T Tauri stars (TTSs) exhibit more intense X-ray flares than main-sequence stars, driven by their strong magnetic activity. While X-ray surveys are primarily biased toward energetic events, optical observations of white-light flares (WLFs) are capable of detecting flares with bolometric energies of $E_{\mathrm{flare}} \lesssim 10^{36}$ erg. Here, we conducted 1-s cadence monitoring observations of over 200 TTSs toward the Taurus star-forming region using the wide-field Tomo-e Gozen camera on the 1.05 m Kiso Schmidt Telescope. The 1-s cadence enabled us to resolve the temporal structure of short-duration flares and precisely measure their energies. We detected seven flares with FWHM durations of $40$--$10^3$ s and energies of $E_{\mathrm{flare}} \sim 10^{32}$--$10^{34}$ erg. These flares, combined with previous optical flare observations, reveal a trend consistent with the theoretical duration–energy scaling $\tau \propto E^{1/3}$. Furthermore, compared with flares on M-type main-sequence stars of similar energies, TTS flares exhibit comparable rise times but systematically longer decay times by a factor of $\sim 2$. This difference might reflect sustained heating supplied by magnetic loops that are larger and more complex than those of main-sequence stars.
\end{abstract}

{\footnotesize 
\setlength{\baselineskip}{0.7\baselineskip}
This is a pre-copyedited, author-produced version of an article accepted for publication in "Publications of the Astronomical Society of Japan" following peer review. The version of record (PASJ, 2026, Vol.78, p.2517) is available online at \url{https://doi.org/10.1093/pasj/psag150}.}
\vspace{-5mm}

\section{ Introduction }\label{sec:1}
Low-mass pre-main-sequence (PMS) stars, known as T Tauri stars (TTSs), exhibit extremely strong magnetic activity driven by their deep convective envelopes and rapid rotation. Their magnetic activity has been extensively investigated through X-ray surveys of star-forming regions. These observations have revealed highly energetic flares with energies of $\sim 10^{36}\text{--}10^{38}\ \mathrm{erg}$ \citep[e.g.,][]{Feigelson1999, Wolk2005, Getman2008, GF2021}, far exceeding those of solar flares ($\sim 10^{28}\text{--}10^{32}\ \mathrm{erg}$; \citealt{Shibata2011}) and superflares on solar-type stars ($\sim 10^{33}\text{--}10^{36}\ \mathrm{erg}$; \citealt{Maehara2012}). \citet{Getman2021} provided important insights into the flare energy distributions in PMS stars, as well as their dependence on stellar mass and the presence of protoplanetary disks. Furthermore, analyses of long-duration events have identified enormous magnetic loop structures extending several stellar radii and potentially connecting the stellar surface to the inner edge of the disk \citep{Favata2005, Reale2018}.

These flares may also play a key role in the evolution of protoplanetary disks. High-energy particles and hard X-rays produced during flares can ionize disk gas and thereby influence both the disk dynamics and chemical evolution \citep{Brunn2024, Washinoue2024}. Understanding flare activity in TTSs is therefore important not only for clarifying the nature of magnetic activity in young stars, but also for evaluating its impact on protoplanetary environments and planet formation.

Stellar flares are observed not only in X-rays, but also as impulsive brightenings at optical wavelengths, commonly referred to as white-light flares (WLFs). In the standard flare model, magnetic reconnection accelerates nonthermal electron beams that propagate along magnetic loops and penetrate into the chromosphere. The resulting heating and compression of the lower atmosphere produce optical continuum emission. Subsequently, hot plasma evaporates into the magnetic loops and emits X-rays \citep[see reviews by][and references therein]{Shibata2011, Kowalski2024}. Recent high-cadence optical surveys have begun to detect WLFs from TTSs. Such detections have been reported using Kepler, with cadences of 1--30 min \citep{Gizis2017, Kospal2018, Guenther2021}, TESS (Transiting Exoplanet Survey Satellite), with cadences of 20 s -- 2 min \citep{Gilbert2022, Kumbhakar2023, Lin2023}, and NGTS (Next Generation Transit Survey), with a cadence of 13 s \citep{Jackman2020}. Recently, the extensive TESS observations have enabled statistical studies of flare activity. In particular, \citet{Feinstein2020, Feinstein2024} investigated the dependence of flare occurrence rates on spectral type and age using large samples of young stars drawn from multiple star-forming regions, including hundreds of TTSs.

In this study, we conducted a wide-field survey of the Taurus star-forming region at a 1-s cadence using the Tomo-e Gozen camera on the Kiso Schmidt Telescope to investigate short-duration WLFs on TTSs. The 1-s cadence observations enable the rise and decay phases of short-duration flares to be resolved, including finer substructures in their light curves. In fact, previous Tomo-e Gozen observations detected 22 short-duration flares on M-dwarf stars, with rise times ranging from 5 to 100 s \citep{Aizawa2022}. Here, we apply this high-time-resolution observational approach to TTSs. In addition, its wide field of view enabled monitoring of more than 200 TTSs in a single observed field, allowing an unbiased statistical investigation of their flare activity.

This paper is organized as follows. In section 2, we describe the instrument and observational strategy. section 3 presents the data reduction procedures and flare detection methods. In section 4, we report the detected flares and their physical properties. In section 5, we discuss the implications of our results. Finally, section 6 summarizes the main conclusions of this study.

\section{ Observations }\label{sec:observation}
\subsection{Instruments}\label{subsec:instruments}
\begin{figure*}[htbp]
    \centering
    \includegraphics[width=0.7\linewidth]{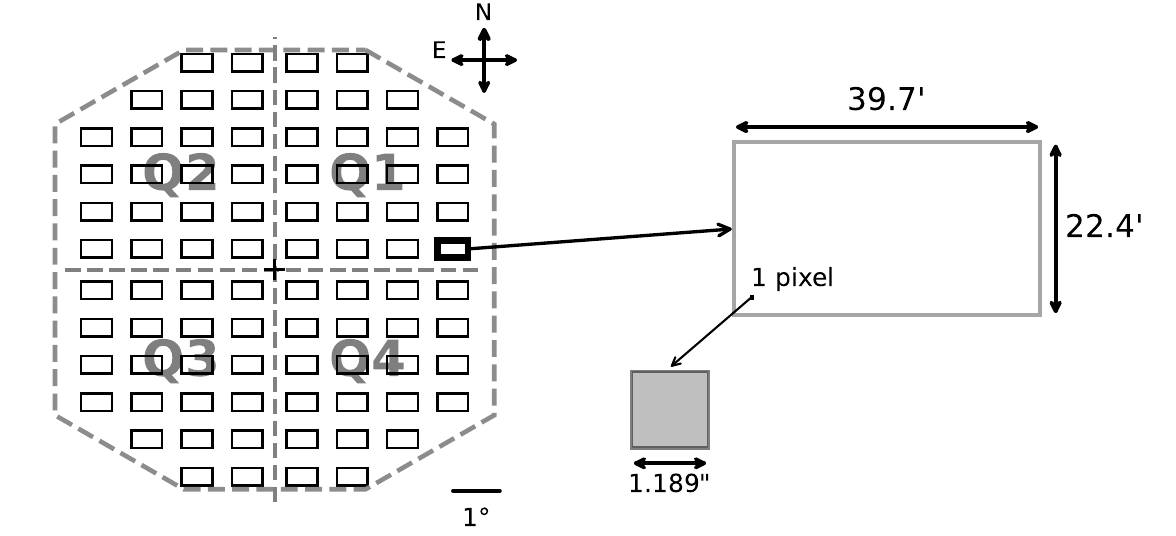}
    \caption{\raggedright Layout of the Tomo-e Gozen camera focal plane. The detector array is composed of 84 CMOS image sensors arranged in a mosaic configuration, divided into four quadrants (Q1–Q4). The central cross indicates the optical axis of the system. The orientation of the field is shown by the arrows (North up, East to the left). Each rectangular element represents an individual sensor, which has a field of view of $39.7' \times 22.4'$, with a pixel scale of $1.189''~\text{pixel}^{-1}$. The detectors collectively cover 20.8 deg$^2$ on the sky.\\
    {Alt text: Monochrome schematic diagram. The left panel shows the detector layout with a one degree scale bar. The right panel shows a single sensor and pixel with dimensions.}}
    \label{fig:tomoe-det}
\end{figure*}

Observations were conducted using the Tomo-e Gozen camera \citep{Sako2018} mounted on the 1.05 m Kiso Schmidt Telescope \citep{Takase1977}. Tomo-e Gozen is an instrument equipped with 84 CMOS image sensors within the telescope's $\sim9^\circ$ diameter field of view (FoV), providing a total FoV of 20.8 $\text{deg}^2$ and capable of high-cadence imaging at up to 2 fps. As illustrated in figure \ref{fig:tomoe-det}, the sensors are organized into four units (Q1–Q4), each containing 21 sensors. Each sensor has $2000 \times 1128$ pixels with a pixel scale of $1.189''~\text{pixel}^{-1}$, providing sufficient sampling for the typical seeing of $4''-8''$. The system operates without filters, covering a broad optical wavelength range of approximately 300--1000 nm \citep{Kojima2018}.

\subsection{Targets and observation strategy}\label{subsec:target}
The primary targets of this study are TTSs located in the Taurus star-forming region at a distance of $d \sim 140$ pc. As our source list, we first adopted the 467 objects identified as Taurus members by \citet{Luhman2023} based on high-precision astrometric and proper-motion data from the Gaia mission \citep{Gaiamission}. Because the number of detected flares among the primary sample is limited, we additionally included 17 objects\footnote{CIDA-13, HBC 352, HBC 354, HBC 355, HBC 356, HBC 358, HBC 359, HBC 360, HBC 361, HBC 362, HBC 376, HBC 407, 2MASS J04080782+2807280, 2MASS J04124858+2749563, 2MASS J04555288+3006523, J2-157, St34} from the Taurus TTS catalog of \citet{Kenyon2008} as supplementary targets. These objects were excluded from Taurus membership in previous studies \citep{Luhman2009, EL2017, Luhman2018} because their parallaxes or proper motions suggest that they are not members of the Taurus star-forming region. Since these objects were added to increase the number of available flare events, they are not included in the flare frequency analysis in section \ref{subsec:FFD} but are used in all other analyses based on flare properties.

\begin{figure*}[htbp]
    \centering
    \includegraphics[width=0.7\linewidth]{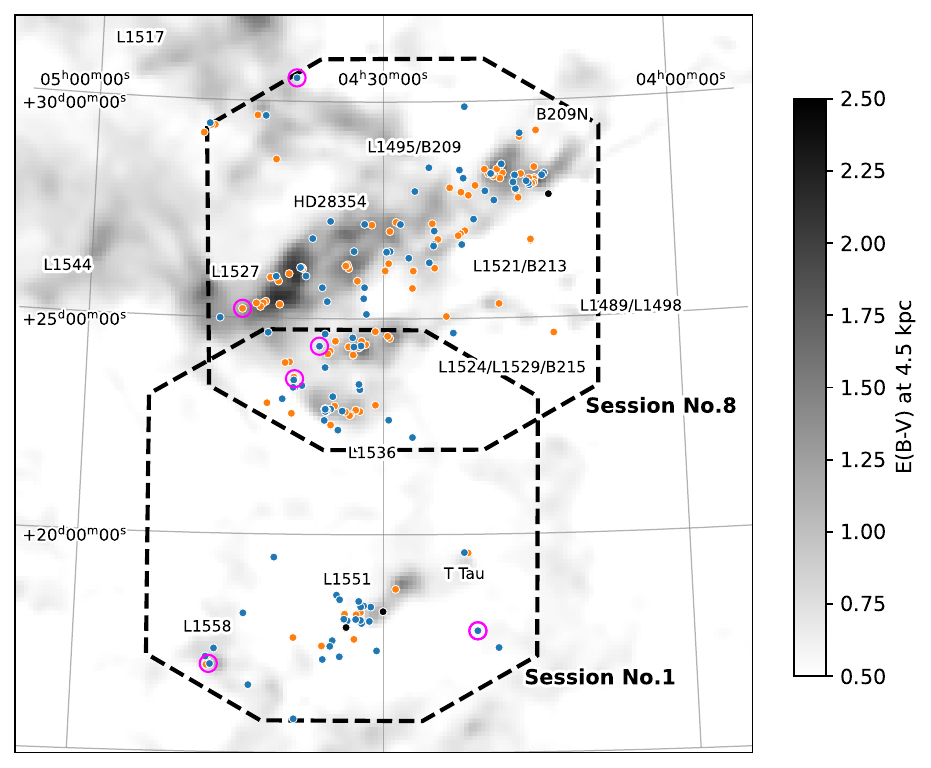}
    \caption{\raggedright Observed fields toward the Taurus star-forming region. The background image shows the $E(B-V)$ map compiled by \citet{Schlafly2014}, available at \url{https://faun.rc.fas.harvard.edu/eschlafly/2dmap/}. Colored points indicate the TTSs included in our analysis: orange, blue, and black correspond to disk-bearing (Class~I and II), disk-free (Class~III), and sources without class information, respectively, based on classifications compiled from \citet{Luhman2019} and \citet{Kenyon1995}. Magenta circles indicate TTSs on which flares were detected in this study. The dashed polygons outline the fields observed in sessions No.~1 and No.~8. Physical gaps between detectors were compensated for by adopting slightly different telescope pointings in different observing sessions.\\
    {Alt text: Spatial distribution map with a grayscale bar for background image.}}
    \label{fig:field_plot}
\end{figure*}

Figure \ref{fig:field_plot} shows the spatial distribution of the targets and representative observed fields. In order to observe as many objects in our source list as possible, we pointed to the southern region in observing sessions No. 1--7 and to the northern region in sessions No. 8--13, out of a total of 13 observing sessions. For each region, slightly different telescope pointings were adopted in different observing sessions to compensate for the physical gaps between the detectors. As a result, 356 objects from our source list were observed at least once, of which 239 yielded data of sufficient quality for the subsequent analysis.

\subsection{Data acquisition}\label{subsec:data-acquisition}
All observations were conducted with a 1.0 s cadence in high-gain mode \citep{Sako2018}. We performed a total of 13 sessions, with each session lasting approximately 1.5–4 hours, accumulating about 38 hours of time series data in total.  A sufficient signal-to-noise (S/N) ratio can be achieved for stars in the magnitude range of $G \approx 11 \text{--} 16.5$ mag with this configuration. The typical seeing for the observing sessions ranged from $4.0''$ to $7.7''$. Detailed information for each session is summarized in table \ref{tab:obs_log}.

\begin{table*}[htb]
  \centering
  \caption{\raggedright Log of observations.}
  \label{tab:obs_log}
  \small
  \begin{tabular}{cccccccc}
    \hline
    Session & Date & Time & Duration\footnotemark[*] & Field Center (J2000.0) & Cadence & PSF FWHM & Remarks \\
    No. & (UT) & (UT) & (min) & (RA, Dec) & (s) & (arcsec) & \\
    \hline
    1 & 2023-11-21 & 14:36--17:09 & 110 & \timeform{04h34m02s.73}, $+$\timeform{20D15'25".0} & 1.0 & 4.2 & Interrupted\footnotemark[$\dagger$] \\
    2 & 2023-11-22 & 14:37--16:49 & 120 & \timeform{04h36m12s.33}, $+$\timeform{20D15'25".0} & 1.0 & 4.2 & \\
    3 & 2023-12-04 & 13:35--15:47 & 120 & \timeform{04h36m12s.33}, $+$\timeform{20D31'37".0} & 1.0 & 4.1 & \\
    4 & 2023-12-08 & 13:36--15:48 & 120 & \timeform{04h34m02s.73}, $+$\timeform{20D31'37".0} & 1.0 & 4.0 & \\
    5 & 2023-12-13 & 13:09--14:43 & 86 & \timeform{04h34m02s.73}, $+$\timeform{20D47'49".0} & 1.0 & 5.2 & Terminated\footnotemark[$\ddagger$] \\
    6 & 2024-01-13 & 13:29--15:41 & 120 & \timeform{04h36m12s.33}, $+$\timeform{20D47'49".0} & 1.0 & 7.4 & \\
    7 & 2024-01-16 & 10:12--14:29 & 228 & \timeform{04h36m12s.33}, $+$\timeform{20D47'49".0} & 1.0 & 7.7 & Interrupted\footnotemark[$\S$] \\
    8 & 2024-11-24 & 12:56--16:48 & 210 & \timeform{04h28m00s.00}, $+$\timeform{26D30'00".0} & 1.0 & 5.8 & \\
    9 & 2024-11-25 & 13:28--18:36 & 230 & \timeform{04h30m09s.60}, $+$\timeform{26D30'00".0} & 1.0 & 6.6 & \\
    10 & 2024-12-02 & 12:06--16:32 & 240 & \timeform{04h30m09s.60}, $+$\timeform{26D46'12".0} & 1.0 & 5.0 & \\
    11 & 2024-12-04 & 12:03--16:29 & 240 & \timeform{04h28m00s.00}, $+$\timeform{26D46'12".0} & 1.0 & 6.3 & \\
    12 & 2024-12-09 & 12:06--16:32 & 240 & \timeform{04h28m00s.00}, $+$\timeform{27D02'24".0} & 1.0 & 5.9 & \\
    13 & 2024-12-11 & 12:08--16:34 & 240 & \timeform{04h30m09s.60}, $+$\timeform{27D02'24".0} & 1.0 & 6.8 & \\
    \hline
  \end{tabular}
  \begin{itemize}
    \item[*] Total effective observing time excluding major interruptions.
    \item[$\dagger$] Interrupted for approximately 30 min due to bad weather.
    \item[$\ddagger$] Terminated after 86 min due to bad weather.
    \item[$\S$] Interrupted for 5 min by another observing program.
  \end{itemize}
\end{table*}

\section{ Data reduction and flare detection }\label{sec:reduction}
\subsection{Photometry and light-curve production}\label{subsec:photometry}
The raw data were processed through the Tomo-e Gozen data reduction pipeline (Sako et al. in preparation), which performs primary reductions including dark-frame subtraction and flat-fielding. This process yields cube-format FITS files embedded with World Coordinate System (WCS) parameters. We utilized the Python library SEP \citep{SEP}, based on Source Extractor \citep{SExtractor}, to estimate and subtract the background for each individual frame within the cube FITS files. 

To account for temporal variations in the point spread function (PSF) and potential crowding at second-scale cadence, we employed PSF-fitting photometry. The PSF was modeled by fitting elliptical Gaussian profiles to bright, isolated stars for each sensor and each frame. Using these models, we performed photometry on all objects cataloged in Gaia DR3 \citep{Gaiamission, GaiaDR3} with $G \lesssim 16.5$ mag within the field of view. 

From the resulting raw light-curves, systematic trends common to all stars within each sensor were extracted and removed using Singular Value Decomposition (SVD). This method has been widely implemented in the data analysis of the Kepler mission \citep{Stumpe2012, Smith2012} as well as in previous flare studies using Tomo-e Gozen \citep{Aizawa2022}. This procedure effectively mitigates the impact of non-uniform atmospheric transmittance variations across the wide field of view.

\subsection{Flare detection}
We visually searched the light-curves of the 239 observed TTSs and identified flare candidates. Each candidate was further inspected by reviewing the original image sequence and photometric quality to exclude non-astrophysical artifacts, such as bad pixels or the passage of moving objects.\par
For comparison, we also performed flare detection on the field stars. Since the total number of field stars reached $\approx 10^5$, making visual inspection of all light-curves impractical, we implemented the following automated detection algorithm:
\begin{enumerate}
    \item The local baseline and noise level ($\sigma$) were calculated by smoothing the light-curve with a sliding window of size $W$.
    \item Brightening events were identified as candidates when a sequence of consecutive data points exceeding the baseline by $1.5\sigma$ (to define continuous brightenings) contained at least five points exceeding $2.5\sigma$ (the primary detection threshold).
    \item Similar to the procedure applied to the TTSs, non-stellar artifacts were subsequently removed.
\end{enumerate}
By varying the window size $W$, we successfully extracted flares across a wide range of timescales, specifically $10 \text{ s} \lesssim t_{\text{FWHM}} \lesssim 10^3 \text{ s}$. Although this algorithm is less sensitive to low-amplitude flares and thus has lower completeness compared to visual inspection, it provided a sufficiently large sample size for a robust analysis. Because we do not compare flare occurrence rates or energy distributions between TTSs and field stars, the differences in detection methods and their completeness do not affect the subsequent analyses.

\section{ Results }
We identified seven flare events from six individual TTSs (figure \ref{fig:flare_lightcurve}). Among the six flare-host TTSs, four are confirmed members of the Taurus star-forming region according to the catalog of \citet{Luhman2023}, while the remaining two (J2-157, CIDA-13) are candidate foreground TTSs included only in \citet{Kenyon2008}. For comparison, a total of 38 flares were detected from 36 field stars among all the field stars. Three representative examples of these field-star flares are shown in figure \ref{fig:fieldflare_example}.

\begin{figure*}[htbp] 
  \centering
  \subfloat{\includegraphics[width=0.8\textwidth]{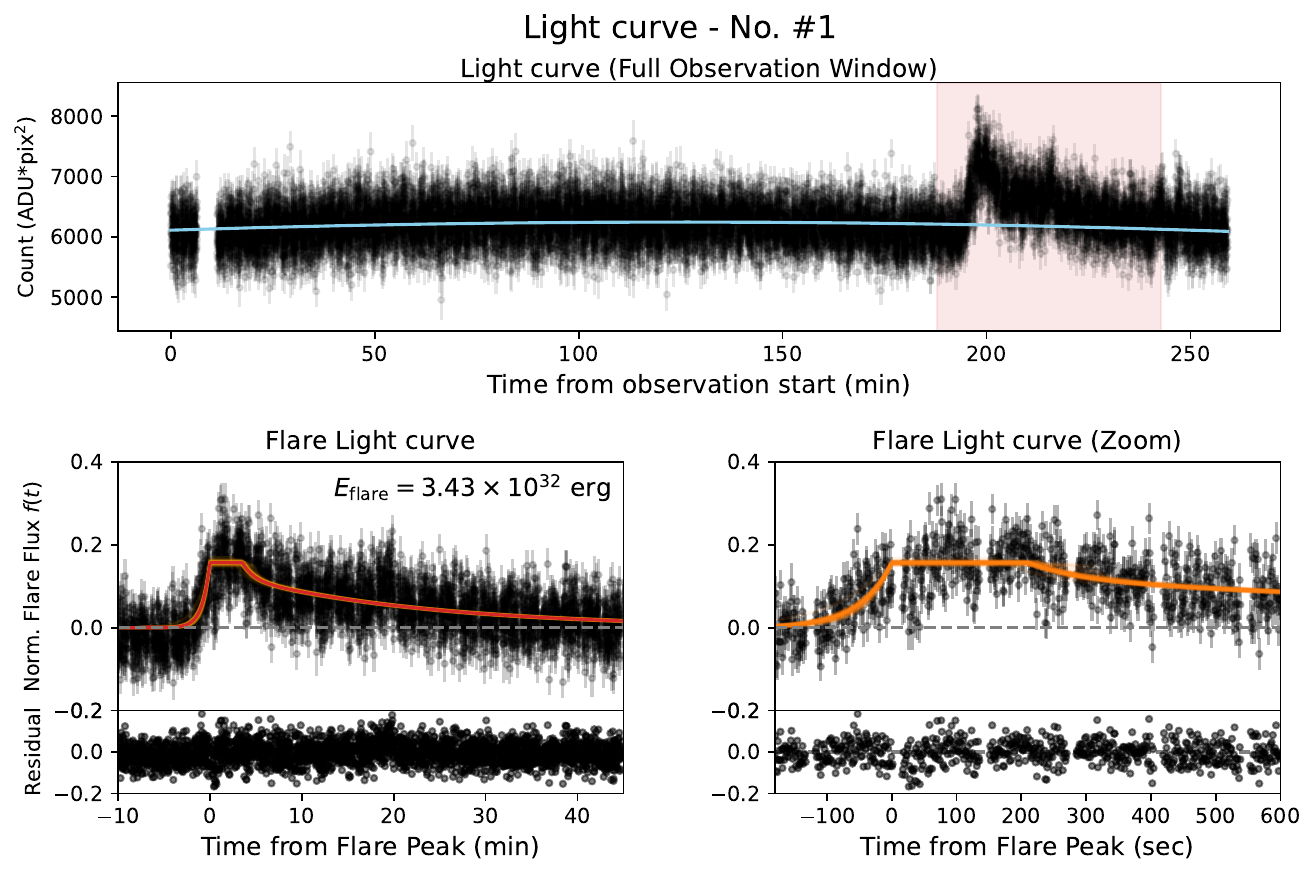}} \\
  \subfloat{\includegraphics[width=0.8\textwidth]{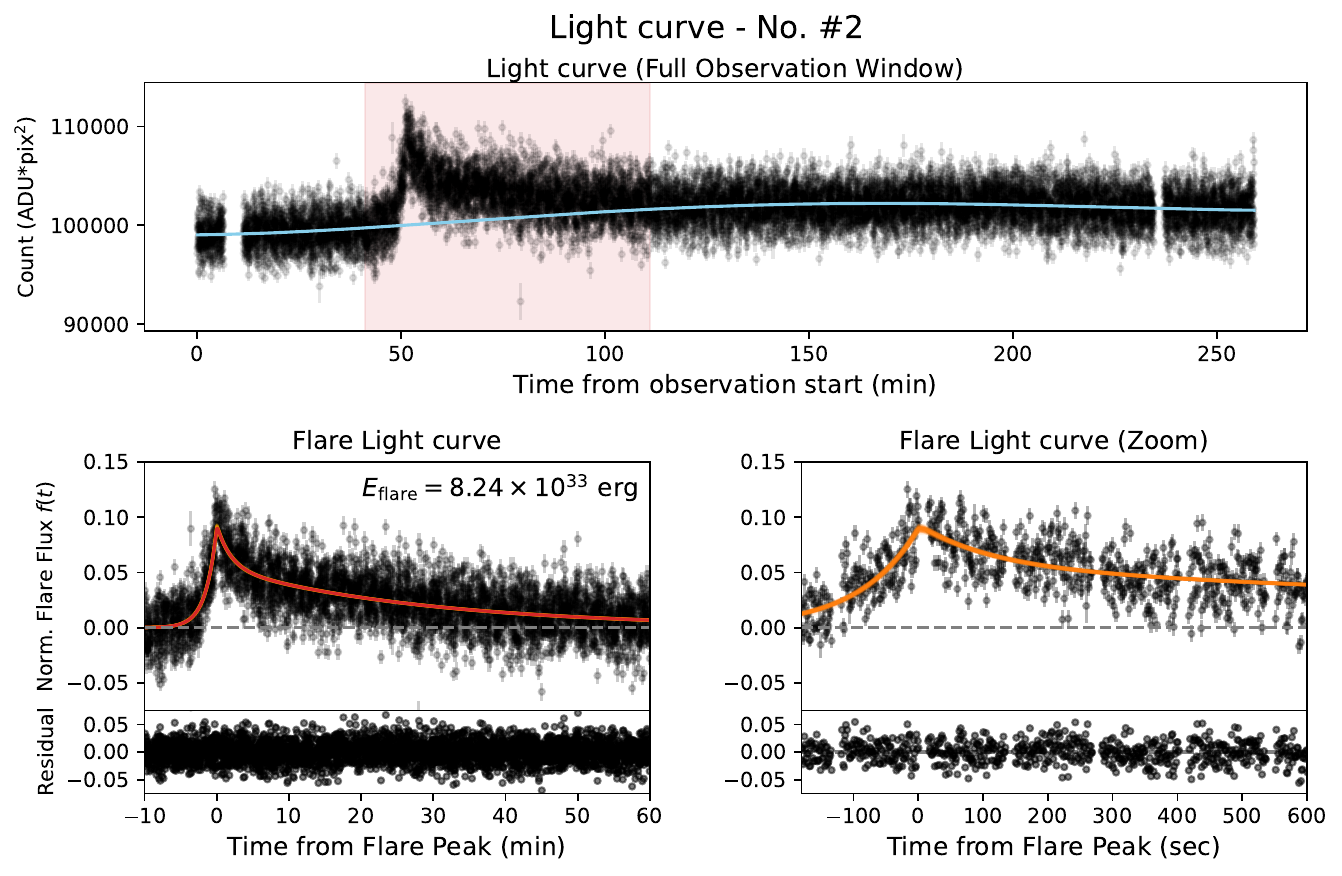}}
  \caption{\raggedright Top: Full light-curve over the entire observation window shown in observed counts (black dots), together with the estimated baseline (blue line) and the time interval used for flare fitting (red shaded region). Bottom-left: Flare light-curve after baseline subtraction, shown as the normalized flare flux $f(t)$ (black dots), together with the best-fit flare model (orange line) and residuals (lower sub-panel). Bottom-right: Enlarged view of the flare near the peak in flare flux. (To be continued)\\
  {Alt text: Two sets of line graphs showing light-curves of flare number one and number two. Part one.}}
  \label{fig:flare_lightcurve}
\end{figure*}

\begin{figure*}[htbp]
  \ContinuedFloat
  \centering
  \subfloat{\includegraphics[width=0.8\textwidth]{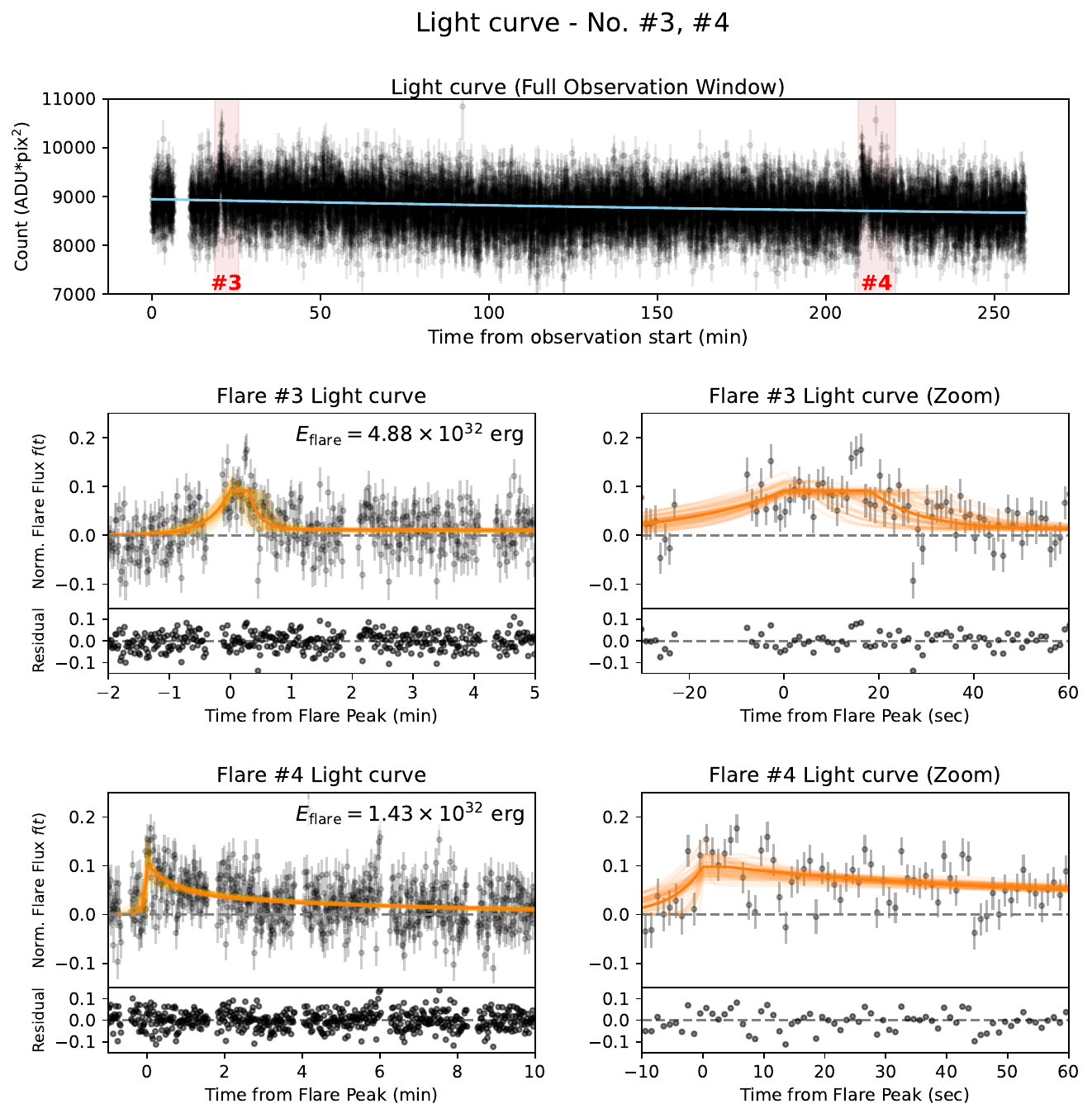}} \\
  \caption{\raggedright (Continued)\\
  {Alt text: Two sets of line graphs showing light-curves of flare number three and number four. Continued.}}
\end{figure*}

\begin{figure*}[htbp]
  \ContinuedFloat
  \centering
  \subfloat{\includegraphics[width=0.8\textwidth]{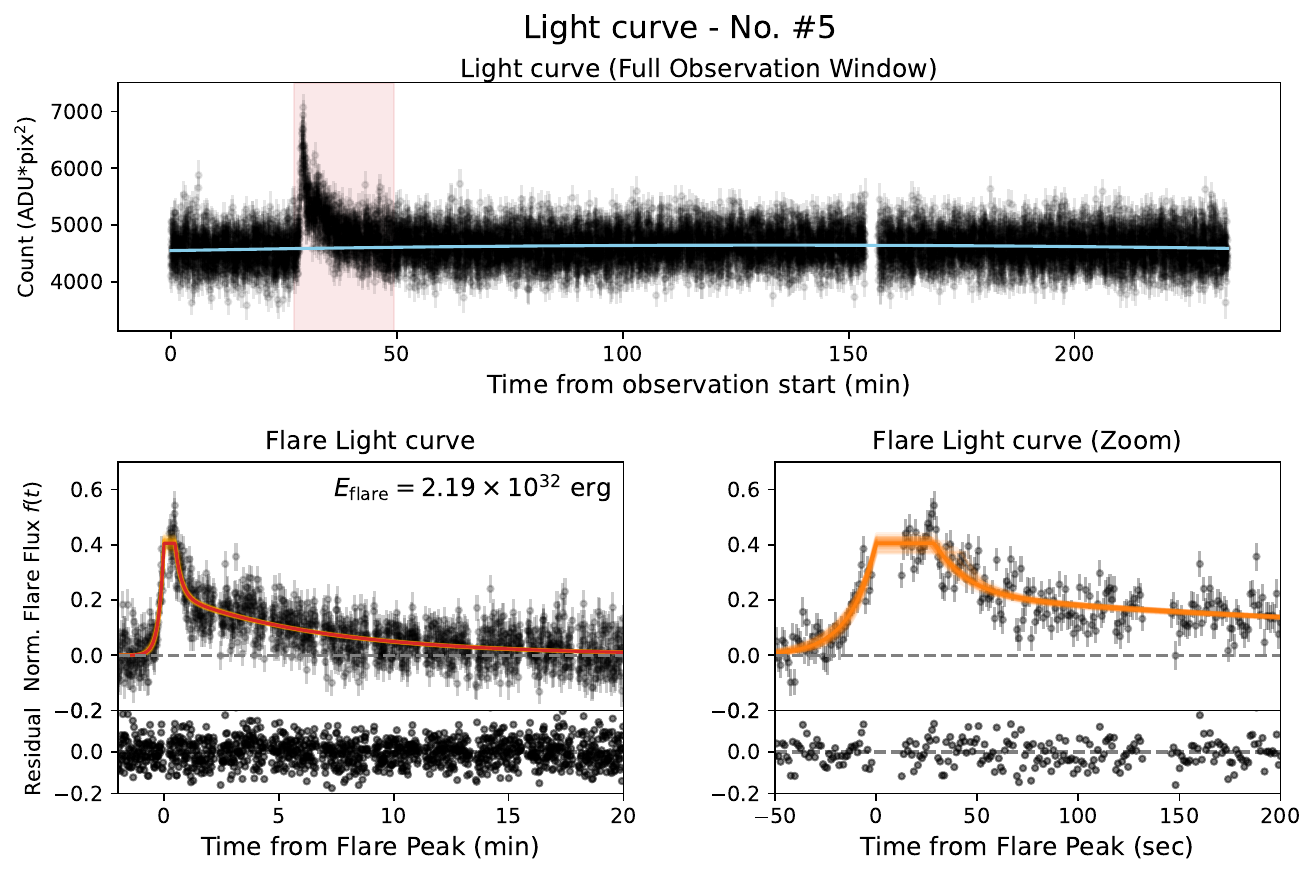}} \\
  \subfloat{\includegraphics[width=0.8\textwidth]{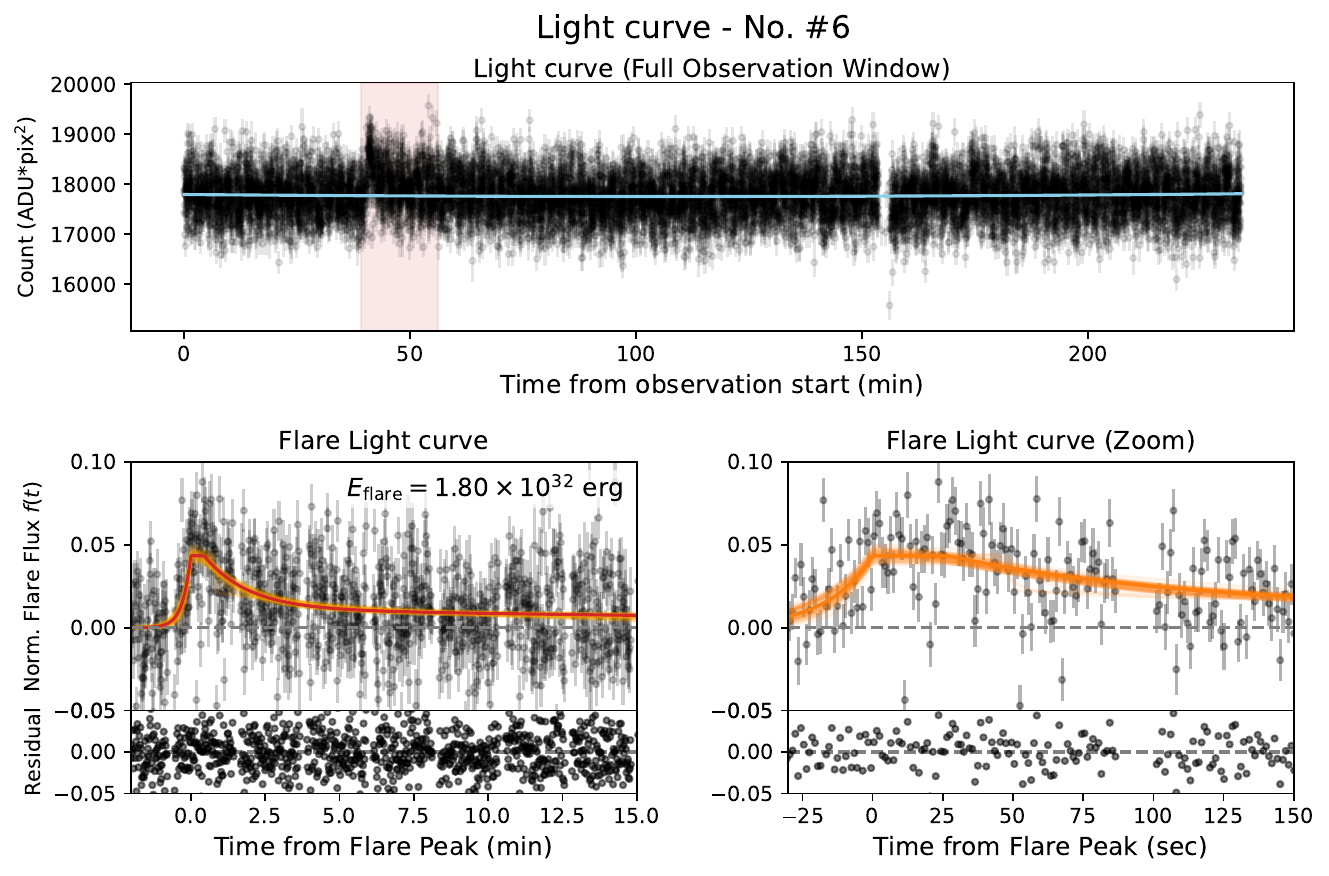}}
  \caption{\raggedright (Continued)\\
  {Alt text: Two sets of line graphs showing light-curves of flare number five and number six. Continued.}}
\end{figure*}

\begin{figure*}[htbp]
  \ContinuedFloat
  \centering
  \subfloat{\includegraphics[width=0.8\textwidth]{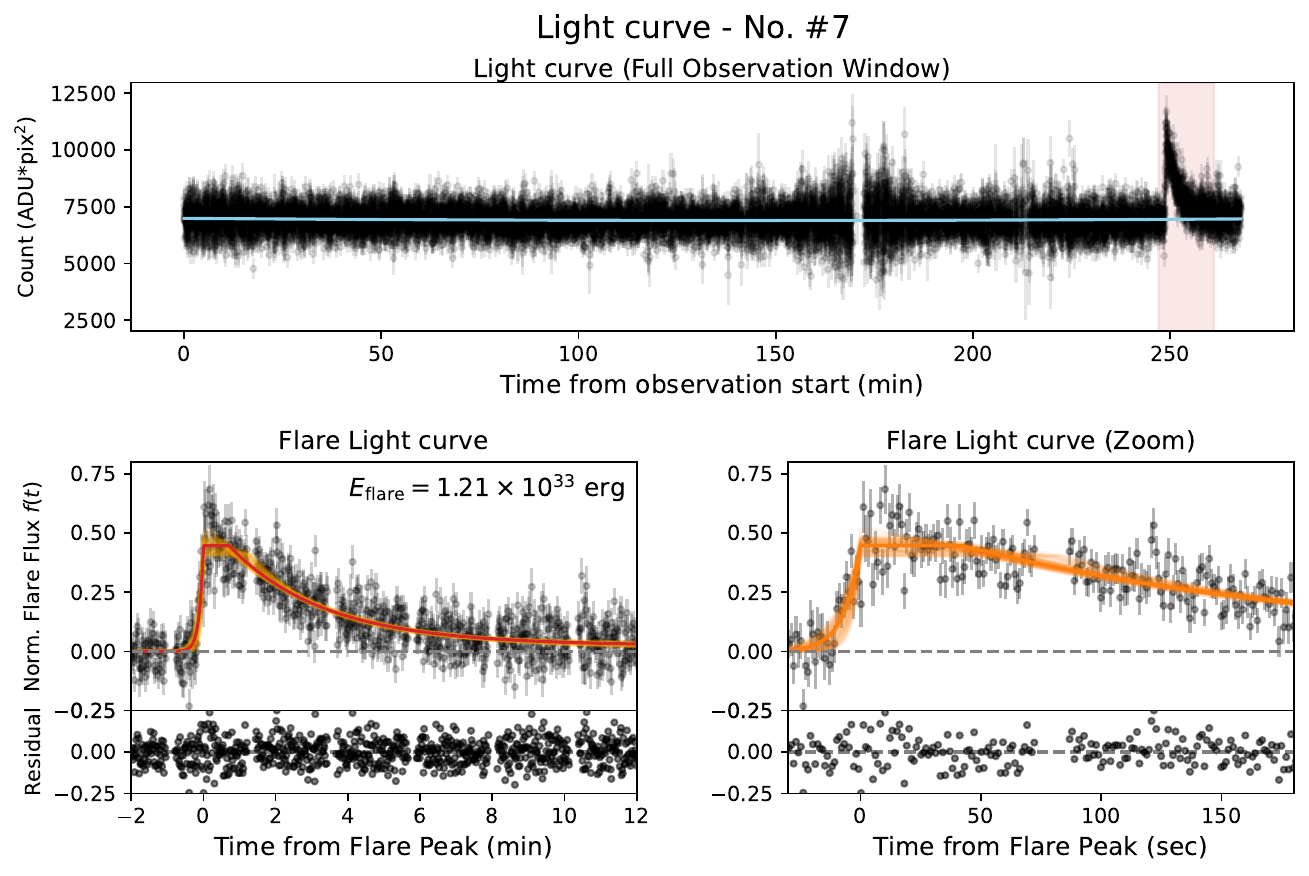}} \\
  \caption{\raggedright (Continued)\\
  {Alt text: Line graphs showing light-curves of flare number seven. Continued.}}
\end{figure*}

\begin{figure*}[htbp]\label{fig:fieldflare_example}
  \centering
  \includegraphics[width=0.8\textwidth]{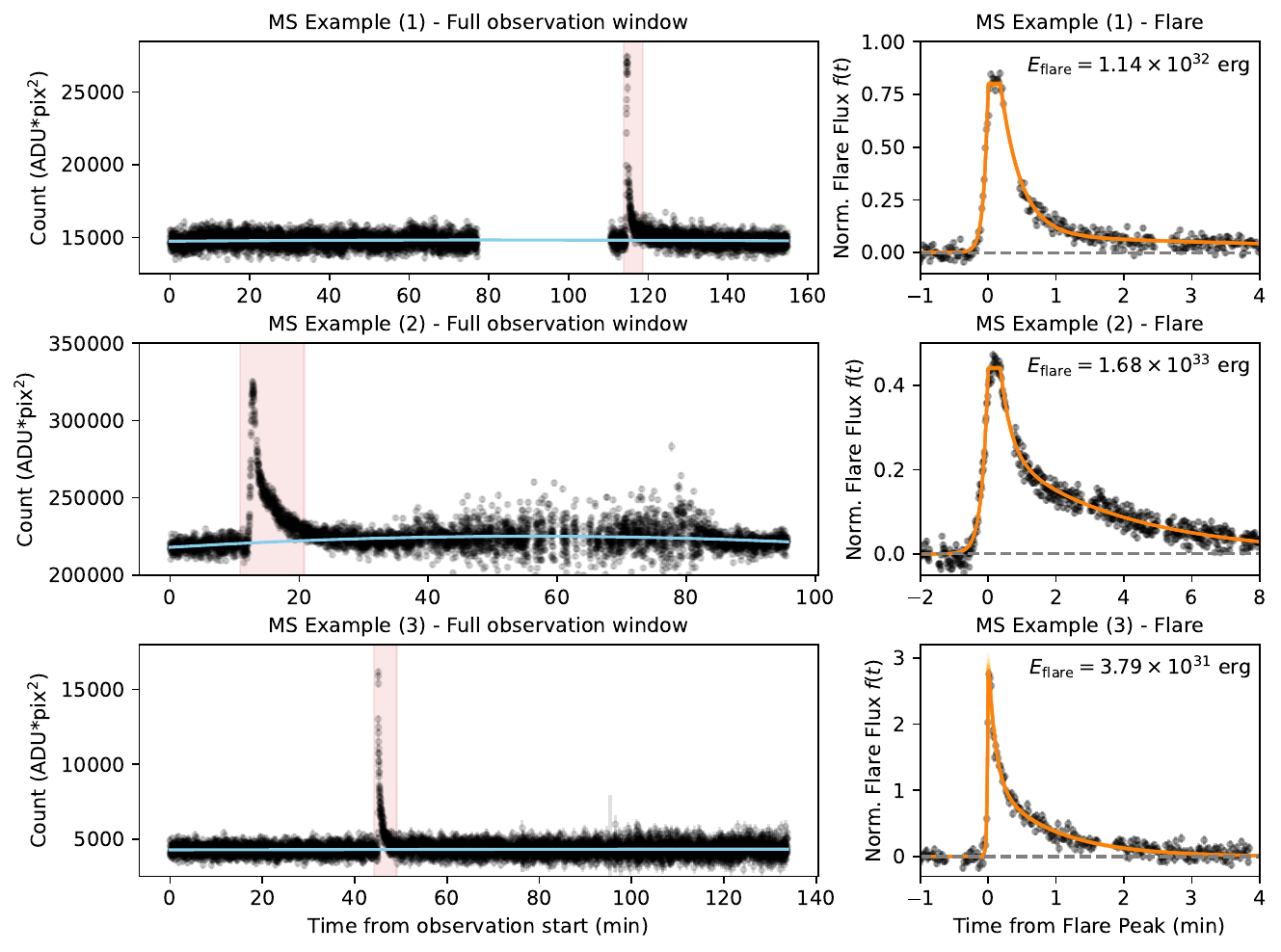} \\
  \caption{\raggedright Three representative examples of field-star flares. For each example, the left panel shows the full light-curve over the entire observation window, while the right panel shows the flare light-curve after baseline subtraction and normalization. The symbols and lines are the same as those in figure~\ref{fig:flare_lightcurve}.\\
  {Alt text: Three sets of line graphs showing representative light-curves of field star flares.}}
\end{figure*}

\subsection{Properties of flare-host stars}
\begin{figure}[h]
    \centering
    \includegraphics[width=0.8\linewidth]{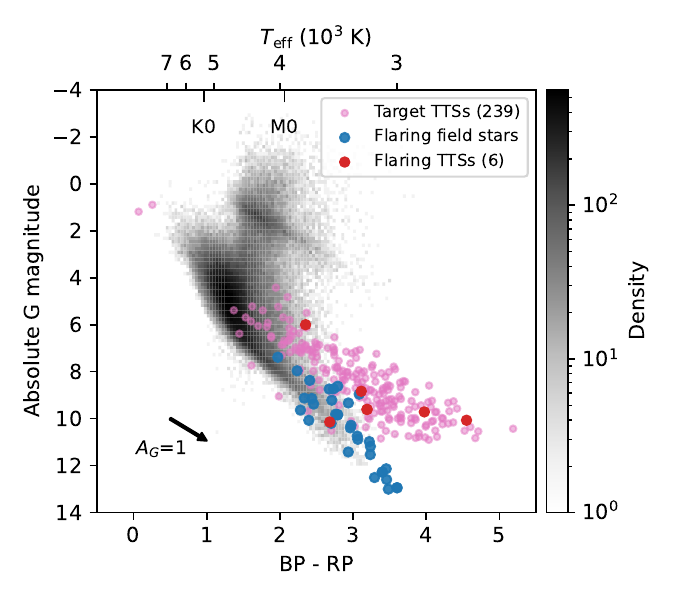}
    \caption{\raggedright Hertzsprung--Russell diagram of the observed targets. The vertical axis represents the absolute $G$ magnitude derived from Gaia parallaxes \citep{GaiaDR3}, while the bottom and top horizontal axes show the $G_{BP} - G_{RP}$ color and the corresponding effective temperature converted using the relations of \citet{Mucciarelli2021, Mann2015}, respectively. The gray-scale density indicates field stars within the observed field of view for which photometry was performed ($G \lesssim 16.5$ mag). Pink dots represent all target TTSs in this study, while red and blue dots indicate TTSs and field stars with detected flares, respectively. The reddening vector corresponding to $A_G = 1$ mag is shown based on \citet{Ahmed2025}.\\
    {Alt text: Hertzsprung–Russell diagram and a grayscale bar.}}
    \label{fig:HRdiagram}
\end{figure}

Figure \ref{fig:HRdiagram} shows the positions of the flare-host TTSs and field stars on the Hertzsprung--Russell (HR) diagram. The target sample (pink dots) is dominated by M-type TTSs, with a small fraction of earlier-type stars, and the flare-host TTSs (red dots) are located among the M-type stars. The flare-host field stars (blue dots) are distributed around the late-K to M-type main-sequence track on the HR diagram.

Among the six flare-host TTSs, three are classified as Class~II objects and three as Class~III objects, whereas the full target sample consists of 114 Class~II and 102 Class~III sources. The flare-host TTSs are also distributed across multiple regions of the Taurus molecular cloud complex, with no clear spatial concentration (see magenta circles in figure \ref{fig:field_plot}). Although the number of detected flare hosts is limited, no obvious dependence of flare occurrence on evolutionary class or spatial distribution is found. The properties of the flare-host TTSs are summarized in table \ref{tab:TTS_property}.

\begin{table*}[htbp]
  \centering
  \caption{\raggedright Properties of the flare-host TTSs.}
  \label{tab:TTS_property}
  \scriptsize
  \begin{tabular}{ccccccccccc}
    \hline
    Flare No. & Name & TIC & Gmag & SpType\footnotemark[*] & Class & $T_{\mathrm{eff}}$ [K] & $R_{\star}$ [$R_{\odot}$] & $M_{\star}$ [$M_{\odot}$] & group\footnotemark[$\dagger$] \\
    \hline
    \#1 & 2MASS J04442713 & 125977598 & 15.49 & M7.25\footnotemark[(1)] & II\footnotemark[(2)] & 2507\footnotemark[(3)] & 0.61\footnotemark[(8)] & 0.59\footnotemark[(8)] & L1527\\
    & +2512164 & & & & & & & & \\
    \#2 & DQ Tau  & 436614017 & 12.46 & M0.6\footnotemark[(1)] & II\footnotemark[(2)] & 3700/3500\footnotemark[(4)] & 1.05/1.00\footnotemark[(5)] & 0.63/0.59\footnotemark[(4)] & L1558\\
    \#3, \#4 & J2-157  & 435917166 & 14.86 & M4.7\footnotemark[(6)] & III\footnotemark[(6)] & 3050\footnotemark[(6)] & 0.53\footnotemark[(8)] & 0.53\footnotemark[(8)] & - \\
    \#5 & 2MASS J04363248 & 427770178 & 16.07 & M8\footnotemark[(1)] & III\footnotemark[(2)] & 2724\footnotemark[(6)] & 0.47\footnotemark[(8)$\ddagger$] & 0.47\footnotemark[(8)$\ddagger$] & L1536 \\
    & +2421395 & & & & & & & & \\
    \#6 & 2MASS J04391586  & 118679341 & 14.35 & M4.9\footnotemark[(1)] & II\footnotemark[(2)] & 3135\footnotemark[(8)] & 0.68\footnotemark[(8)] & 0.65\footnotemark[(8)] & L1524/L1529/ \\
    & +3032074 & & & & & & & & B215 \\
    \#7 & CIDA-13  & 408565248 & 15.54 & M3.5\footnotemark[(7)] & III\footnotemark[(7)] & 3340\footnotemark[(8)] & 0.39\footnotemark[(8)] & 0.19\footnotemark[(7)] & - \\
    \hline
  \end{tabular}
  \small
  \begin{itemize}
    \item[*] Spectral type.
    \item[$\dagger$] Associated molecular clouds in the Taurus star-forming region \citep{Luhman2023}.
    \item[$\ddagger$] TIC parameters for 2MASS 04221332+1934392 (Class III TTS with the same spectral type) are used, as those for the target are not available.
    \item[] References of stellar parameters: (1) \citet{Luhman2023}; (2) \citet{Luhman2019}; (3) \citet{Kumbhakar2023}; (4) \citet{Czekala2016}; (5) \citet{Tofflemire2017}; (6) \citet{Herczeg2014}; (7) \citet{Muzerolle2003}; (8) TESS Input Catalog \citep{TIC}
  \end{itemize}
\end{table*}

\subsection{Flare light-curve morphologies}
The detected flares were predominantly characterized by "classical" profiles, featuring a rapid rise followed by a gradual decay \citep{Davenport2014}. However, several events exhibited "flat-top" structures, in which the flux remained nearly constant around the flare peak for durations ranging from several seconds to minutes. Such morphologies are reported in other high-cadence observations \citep{Howard2020, Aizawa2022}.

Additionally, secondary bump-like structures were observed approximately 20 and 4 minutes after the peaks in Flare No. \#1 and \#5, respectively. These features may represent "complex" flares, in which multiple peaks appear during a single flare event \citep{Davenport2014, Howard2020}. However, because the secondary enhancements were only marginally above the typical noise level, we treated them as parts of single flare events rather than fitting them as independent components.

\subsection{Light-curve model fitting}\label{subsec:fitting}
First, the quiescent baseline was estimated by fitting a second-order polynomial, using the least-squares method, to the full observing session excluding the flare interval identified through visual inspection. For one specific event (Flare No. \#2), a second-order polynomial did not provide an adequate fit, and a fourth-order polynomial was therefore adopted instead. We then isolated the normalized flare flux, $f(t) = F_{\text{flare}}(t) / \bar{F}$, by subtracting the estimated baseline from the observed flux and normalizing the resulting flare component, $F_{\text{flare}}(t)$, by the mean quiescent flux, $\bar{F}$.\par
\begin{figure}[htbp]
    \centering
    \includegraphics[width=0.8\linewidth]{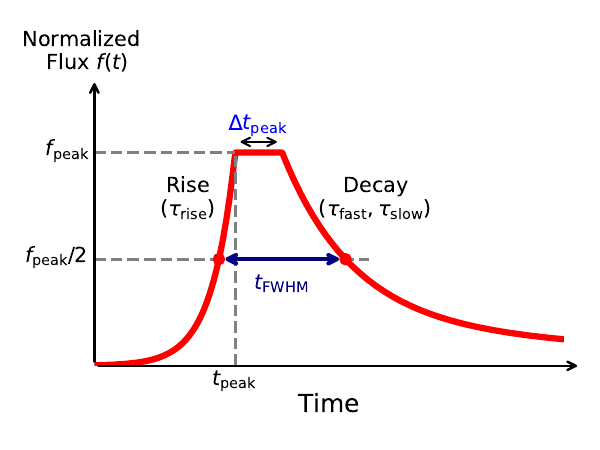}
    \caption{\raggedright Schematic illustration of the flare light-curve model [equation (\ref{eq:flare_model})]. See section \ref{subsec:fitting} for the notations.\\
    {Alt text: Line graph.}}
    \label{fig:flare_model}
\end{figure}

For the flare profile, we adopted a seven-parameter model based on the empirical flare template of \citet{Davenport2014}, incorporating the flat-top extension introduced by \citet{Aizawa2022}. To reduce the number of free parameters, the rise phase was simplified to a single exponential function as follows (see also figure \ref{fig:flare_model}):

\begin{eqnarray}\label{eq:flare_model}
\dfrac{F_{\mathrm{flare}}(t)}{\bar{F}} &\equiv& f(t) \nonumber \\
&=& \begin{cases}
  f_{\text{peak}} \exp \left[ \dfrac{t - t_{\text{peak}}}{\tau_{\text{rise}}} \right] \quad (t < t_{\text{peak}}), \\[18pt]
  
  f_{\text{peak}} \quad (t_{\text{peak}} \le t \le t_{\text{peak}} + \Delta t_{\text{peak}}), \\[18pt]
  
  \begin{aligned}
    & \mathcal{C} f_{\text{peak}} \exp \left[ - \frac{t - t_{\text{peak}} - \Delta t_{\text{peak}}}{\tau_{\text{fast}}} \right] \\
    & + (1 - \mathcal{C}) f_{\text{peak}} \exp \left[ - \frac{t - t_{\text{peak}} - \Delta t_{\text{peak}}}{\tau_{\text{slow}}} \right]
  \end{aligned} \\
  \quad (t > t_{\text{peak}} + \Delta t_{\text{peak}}),
\end{cases}
\end{eqnarray}

where $f_{\text{peak}}$ is the peak amplitude, $t_{\text{peak}}$ is the start time of the peak, $\Delta t_{\text{peak}}$ is the duration of the flat-top, $\tau_{\text{rise}}$ is the rise time constant, $\tau_{\text{fast}}$ and $\tau_{\text{slow}}$ are the time constants for fast and slow modes of decay, respectively ($\tau_{\mathrm{fast}} < \tau_{\mathrm{slow}}$), and $\mathcal{C}$ is the fractional contribution of the fast-decay component ($0 < \mathcal{C} < 1$).

The seven flare-model parameters were estimated via Bayesian inference using the Markov Chain Monte Carlo (MCMC) method. We adopted a log-likelihood function assuming Gaussian observational errors and uniform priors within physically plausible ranges. Posterior sampling was carried out using the \texttt{emcee} package \citep{emcee} with 32 walkers and 3,000 steps per walker, of which the first 1,000 steps were discarded as burn-in. The best-fit values and their uncertainties were taken as the 50th percentile and the 16th--84th percentile range of the posterior distributions, respectively. The resulting best-fit parameters for each identified flare are summarized in table \ref{tab:fitting_parameters}.

\begin{table*}[htbp]
\centering
  \caption{\raggedright Fitted parameters for seven TTS flares.}
  \label{tab:fitting_parameters}
  \scriptsize
    \begin{tabular}{ccccccccccccc}
    \toprule
        Flare No. & Session No. & $t_{\mathrm{peak}}$ [min]\footnotemark[*] & $\Delta t_{\mathrm{peak}}$ [s] & $\tau_{\mathrm{rise}}$ [s] & $\tau_{\mathrm{fast}}$ [s] & $\tau_{\mathrm{slow}}$ [s] & $f_{\mathrm{peak}}$ & $\mathcal{C}$ \\
    \midrule
        \#1 & 7 & $196.51_{-0.10}^{+0.08}$ & $212.3_{-11.8}^{+17.6}$ & $49.6_{-4.8}^{+4.6}$ & $72.7_{-19.4}^{+20.9}$ & $1253.5_{-46.3}^{+48.9}$ & $0.16_{-0.00}^{+0.00}$ & $0.25_{-0.03}^{+0.03}$ \\[0.5em]
        \#2 & 7 & $51.34_{-0.03}^{+0.03}$ & $7.4_{-5.2}^{+6.8}$ & $91.3_{-2.1}^{+2.1}$ & $116.2_{-7.5}^{+8.0}$ & $1722.0_{-24.8}^{+25.1}$ & $0.09_{-0.00}^{+0.00}$ & $0.39_{-0.01}^{+0.01}$ \\[0.5em]
        \#3 & 7 & $20.40_{-0.16}^{+0.18}$ & $18.1_{-11.9}^{+10.5}$ & $21.9_{-5.8}^{+5.7}$ & $10.3_{-4.3}^{+4.7}$ & $2948.0_{-1909.7}^{+2070.1}$ & $0.09_{-0.01}^{+0.01}$ & $0.87_{-0.04}^{+0.03}$ \\[0.5em]
        \#4 & 7 & $210.64_{-0.04}^{+0.03}$ & $4.0_{-2.8}^{+6.5}$ & $5.1_{-3.3}^{+5.0}$ & $43.2_{-31.5}^{+37.8}$ & $462.2_{-153.0}^{+406.3}$ & $0.10_{-0.01}^{+0.02}$ & $0.59_{-0.10}^{+0.13}$ \\[0.5em]
        \#5 & 8 & $28.82_{-0.02}^{+0.02}$ & $28.8_{-1.9}^{+2.2}$ & $13.1_{-1.4}^{+1.5}$ & $16.4_{-2.4}^{+2.5}$ & $390.8_{-15.5}^{+16.7}$ & $0.41_{-0.01}^{+0.01}$ & $0.47_{-0.02}^{+0.02}$ \\[0.5em]
        \#6 & 8 & $40.71_{-0.04}^{+0.03}$ & $26.7_{-14.4}^{+8.4}$ & $16.3_{-3.0}^{+3.1}$ & $89.0_{-40.0}^{+24.6}$ & $2122.3_{-1276.6}^{+2359.8}$ & $0.04_{-0.00}^{+0.00}$ & $0.74_{-0.12}^{+0.05}$ \\[0.5em]
        \#7 & 13 & $248.85_{-0.06}^{+0.02}$ & $42.6_{-18.8}^{+26.1}$ & $7.0_{-2.1}^{+1.4}$ & $156.8_{-18.8}^{+13.7}$ & $3169.5_{-1929.3}^{+1941.8}$ & $0.45_{-0.03}^{+0.03}$ & $0.93_{-0.03}^{+0.02}$ \\
    \bottomrule
    \end{tabular}
    \small
    \begin{itemize}
        \item[*] Time from Observation start.
    \end{itemize}
\end{table*}

\subsection{Energy estimation}\label{subsec:energy-estimate}
By integrating the flare flux over time, the energy radiated in the specific observation band can be calculated. To convert this into the bolometric flare energy, $E_{\text{flare}}$, spectral information of the flares is required. It is widely accepted that the spectra of stellar WLFs are well-fitted by blackbody radiation with a temperature of $T_{\text{flare}} \approx 10^4$ K \citep[e.g.,][]{Kowalski2016}. In this study, we estimated the bolometric flare energy following the methodology of \citet{Shibayama2013}. Specifically, we assumed that the observed flux variation results from changes in the flare's emitting area, $A_{\text{flare}}(t)$, which radiates as a blackbody at $T_{\text{flare}} = 10^4$ K. Under this assumption, the relative flare flux $f(t)$ is expressed as follows:

\begin{equation}
    f(t) = \dfrac{A_{\text{flare}}(t)}{A_{\star}} \dfrac{\int S_{\lambda} B_{\lambda}(T_{\text{flare}}) d\lambda}{\int S_{\lambda} B_{\lambda}(T_{\star}) d\lambda},
\end{equation}
where $A_{\star} = \pi R_{\star}^2$ is the projected area of the star with radius $R_{\star}$, $T_{\star}$ is the effective temperature of the star, $S_{\lambda}$ is the response function of the observation system, and $B_{\lambda}(T)$ represents the Planck function at temperature $T$. From this equation, the flare emission area $A_{\text{flare}}(t)$ can be derived from the observed $f(t)$ as follows:

\begin{equation}
    A_{\text{flare}}(t) = \pi R_{\star}^2 \frac{\int S_{\lambda} B_{\lambda}(T_{\star}) d\lambda}{\int S_{\lambda} B_{\lambda}(T_{\text{flare}}) d\lambda} f(t).
\end{equation}
Consequently, the bolometric flare energy $E_{\text{flare}}$ is calculated using the Stefan-Boltzmann law as:

\begin{eqnarray}\label{eq:flare_energy}
    E_{\text{flare}} &=& \sigma_{\mathrm{SB}} T_{\text{flare}}^4 \int A_{\text{flare}}(t) dt \nonumber \\
        &=& \pi R_{\star}^2 \sigma_\mathrm{SB} T_{\text{flare}}^4 \frac{\int S_{\lambda} B_{\lambda}(T_{\star}) d\lambda}{\int S_{\lambda} B_{\lambda}(T_{\text{flare}}) d\lambda} \int f(t) dt,
\end{eqnarray}
where $\sigma_{\mathrm{SB}}$ is the Stefan-Boltzmann constant.

In reality, flare temperatures are known to vary, depending on the flare energy and evolving rapidly after the flare peak \citep{Howard2020, Ichihara2025}. To evaluate the effect of the assumed flare temperature on the derived energy, we varied $T_{\mathrm{flare}}$ over the range of $8000\text{--}12000$ K and found that the estimated energy changes by at most $\sim 25\%$ relative to the value obtained at $T_{\mathrm{flare}} = 10^4$ K. Therefore, the flare energies derived in this study are subject to a systematic uncertainty of at least this level.

The physical parameters of each flare derived from the fitting results are summarized in table \ref{tab:flare_parameters}.

\begin{table*}[htbp]
\centering
  \caption{\raggedright Derived parameters for seven TTS flares.}
  \label{tab:flare_parameters}
  \scriptsize
    \begin{tabular}{ccccc}
        \toprule
        Flare No. & $\Delta t_{\mathrm{rise}}$\footnotemark[*] [s] & $\Delta t_{\mathrm{decay}}$\footnotemark[*] [s] & $t_{\mathrm{FWHM}}$\footnotemark[$\dagger$] [s] & $E_{\mathrm{flare}}$\footnotemark[$\ddagger$] [$10^{32}$ erg] \\
        \midrule
        \#1 & $114.0_{-10.9}^{+11.2}$ & $2522.3_{-69.5}^{+75.6}$ & $759.3_{-37.7}^{+37.8}$ & $3.43_{-0.92}^{+0.92}$ \\[0.5em]
        \#2 & $210.3_{-4.6}^{+4.7}$ & $3106.3_{-43.6}^{+43.3}$ & $455.1_{-25.5}^{+28.4}$ & $82.4_{-22.2}^{+22.2}$ \\[0.5em]
        \#3 & $50.5_{-13.4}^{+13.1}$ & $450.5_{-382.0}^{+955.0}$ & $42.4_{-9.6}^{+8.2}$ & $4.88_{-2.97}^{+3.33}$ \\[0.5em]
        \#4 & $11.8_{-7.6}^{+11.6}$ & $651.4_{-154.7}^{+257.1}$ & $72.6_{-37.2}^{+35.5}$ & $1.43_{-0.42}^{+0.56}$ \\[0.5em]
        \#5 & $30.2_{-3.1}^{+3.4}$ & $649.3_{-20.7}^{+22.2}$ & $83.6_{-6.1}^{+7.9}$ & $2.19_{-0.59}^{+0.59}$ \\[0.5em]
        \#6 & $37.6_{-7.0}^{+7.2}$ & $1960.2_{-829.4}^{+1446.6}$ & $130.0_{-21.2}^{+18.7}$ & $1.80_{-0.82}^{+1.29}$ \\[0.5em]
        \#7 & $15.9_{-4.9}^{+3.5}$ & $490.2_{-23.2}^{+30.2}$ & $168.7_{-13.5}^{+13.5}$ & $12.1_{-4.4}^{+4.9}$ \\
        \bottomrule
    \end{tabular}
    \small
    \begin{itemize}
        \item[*] The rise and decay durations are defined as the time intervals during which the flux is $\ge 10\%$ of the peak amplitude in the rise phase (ending at $t= t_{\mathrm{peak}}$) and decay phase (starting from $t=t_{\mathrm{peak}} +\Delta t_{\mathrm{peak}}$), respectively.
        \item[$\dagger$] The FWHM (Full Width Half Maximum) duration represents the total time interval where the flux is $\ge 50\%$ of the peak amplitude (see also figure \ref{fig:flare_model}).
        \item[$\ddagger$] Bolometric flare energy. The quoted uncertainties include the systematic uncertainty associated with the assumed flare temperature ($\sim 25\%$, see section \ref{subsec:energy-estimate}).
    \end{itemize}
\end{table*}

\section{ Discussion }
\subsection{Advantages of 1-s cadence observations}

\begin{figure}[htbp]
    \centering
    \includegraphics[width=0.8\linewidth]{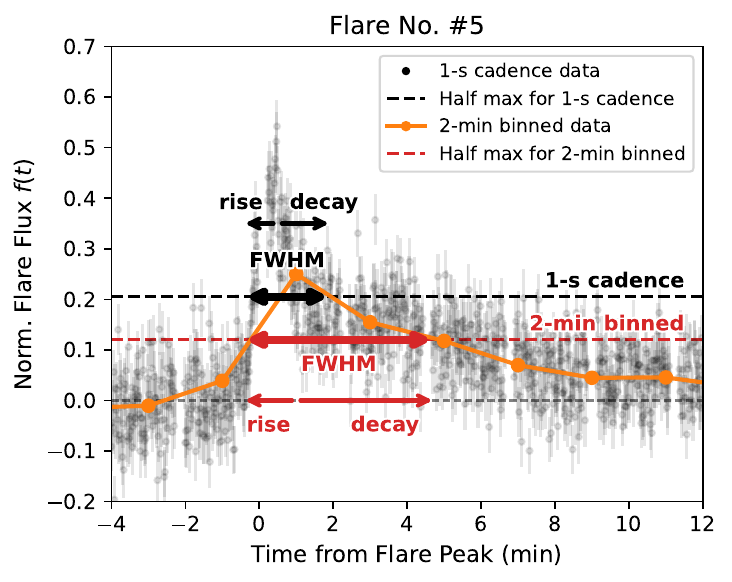}
    \caption{\raggedright The black dots show the original 1-s cadence data of Flare No. \#5 obtained with Tomo-e Gozen, while the orange points show the same light curve binned into 2-min intervals for comparison with the standard TESS cadence. Black and red arrows indicate the FWHM duration and the rise and decay timescales measured from the 1-s cadence data and the 2-min binned data, respectively.\\
    {Alt text: Time-series plot.}}
    \label{fig:binned_lightcurve}
\end{figure}

The 1-s cadence is particularly advantageous for characterizing flares with FWHM durations of a few minutes or less. Figure \ref{fig:binned_lightcurve} shows the light-curve of Flare No. \#5, comparing the original 1-s cadence data with the same light-curve binned into 2-min intervals, corresponding to the standard cadence of TESS. The 1-s cadence allows the peak amplitude and timing to be determined accurately, resulting in more precise measurements of the FWHM duration and the rise and decay timescales. In contrast, the limited number of points around the peak in the 2-min binned data can introduce substantial uncertainties in these quantities. For the flare shown in figure \ref{fig:binned_lightcurve}, the 2-min binned data result in systematic overestimation of the FWHM duration and the rise and decay timescales by a factor of a few. They can also affect the estimated flare energy, which is obtained by integrating the flare light-curve, because the peak and the surrounding temporal structure are not fully sampled. The high time resolution of Tomo-e Gozen therefore provides more reliable measurements of the flare timescales and energies, which are used in the following discussion.

\subsection{Energy--duration relation}\label{subsec:E-dur}

\begin{figure}[htbp]
    \centering
    \includegraphics[width=0.7\linewidth]{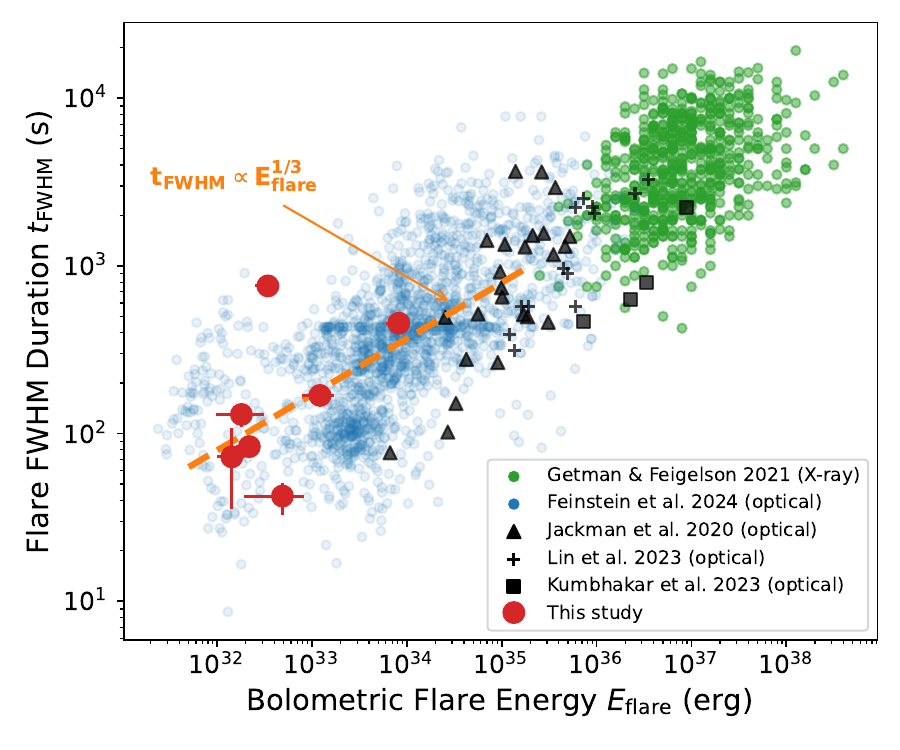}
    \caption{\raggedright Relationship between flare bolometric energy $E_{\mathrm{flare}}$ and FWHM duration $t_{\text{FWHM}}$ for the TTS flares detected in this study (red circles), compared with previous observations from the literature. X-ray flares from \citet{GF2021} are shown in green. Optical flares from \citet{Feinstein2024} are shown in blue, while those from \citet{Jackman2020}, \citet{Lin2023}, and \citet{Kumbhakar2023} are shown in black. For \citet{Feinstein2024}\footnotemark[2], only flares from stars with ages of $< 10$ Myr are shown. The dashed line represents the theoretical scaling relation ($t_{\text{FWHM}} \propto E_{\text{flare}}^{1/3}$) expected from the magnetic reconnection model (equation~\ref{eq:energy-duration-relation}). All literature values have been converted into bolometric energies and FWHM durations for a consistent comparison (see section \ref{subsec:E-dur} for details).\\
    {Alt text: Scatter plot.}}
    \label{fig:Energy_duration}
\end{figure}

\footnotetext[2]{We excluded events with $t_{\mathrm{FWHM}}=0.005$ days ($=432$ s), for which the reported duration remained at the initial value of the fitting procedure used by \citet{Feinstein2024}, suggesting that this value is unlikely to reflect the duration indicated by the data. Even after this exclusion, a weak horizontal pattern remains around this duration.}
\addtocounter{footnote}{1}

Figure \ref{fig:Energy_duration} shows the relationship between bolometric energy and duration for the seven TTS flares detected in this study, compared with data from previous literature. For a consistent comparison, energies from previous studies were converted to bolometric energies. For X-ray observations, we adopted the relation $E_{\mathrm{bol}} \approx 10 E_{\mathrm{X}}$ based on simultaneous multi-wavelength observations by \citet{Flaccomio2018}. For optical observations, the same conversion method described in section \ref{subsec:energy-estimate} was applied. Regarding the duration, we converted the reported durations in the above literature ($\Delta t$) into FWHM durations $t_{\mathrm{FWHM}}$ using a conversion equation $t_{\mathrm{FWHM}} = \Delta t / 8$. This conversion factor (1/8) was derived from the typical ratio between the total duration (defined as the period above 10\% of the peak amplitude) and the FWHM in our sample. It should be noted, however, that this conversion entails an uncertainty of a factor of a few, given the diversity in light-curve morphologies and the differing emission mechanisms in the X-ray band.

The flares detected in this study are located in the short-duration, low-energy regime ($40 \mathrm{~s} \lesssim t_{\mathrm{FWHM}} \lesssim 10^3 \mathrm{~s}$ and $10^{32} \mathrm{~erg} \lesssim E_{\mathrm{flare}} \lesssim 10^{34} \mathrm{~erg}$), compared to previous X-ray and optical studies. The shortest events in our sample would have been challenging to resolve even with high-cadence surveys such as TESS (20-s cadence at fastest) because of the limited number of data points across the flare.

The correlation between energy and duration has been extensively studied for WLFs on solar-type stars in the context of magnetic reconnection \citep{Maehara2015, Namekata2017}. Based on the assumption that a fraction $f$ of the magnetic energy $E_{\mathrm{mag}}$ is converted into flare energy $E_{\mathrm{flare}}$, the energy is scaled as:
\begin{equation}
    E_{\mathrm{flare}} \sim f E_{\mathrm{mag}} \sim f \frac{B^2}{8\pi} L^3,
\end{equation}
where $L$ is the characteristic length scale corresponding to the size of the starspot group at the foot of the magnetic loop. Furthermore, by identifying the flare duration $\tau$ with the magnetic reconnection timescale $\tau_{\mathrm{rec}}$, we have:
\begin{equation}
    \tau \sim \tau_{\mathrm{rec}} \sim \frac{L}{M_{\mathrm{A}} v_{\mathrm{A}}},
\end{equation}
where $M_{\mathrm{A}}$ is the reconnection rate and $v_{\mathrm{A}} = B/\sqrt{4\pi\rho}$ is the Alfvén velocity, with $B$ and $\rho$ denoting the magnetic field strength and the plasma density, respectively. By combining these relations to eliminate $L$, the following scaling law is derived:
\begin{equation}\label{eq:energy-duration-relation}
    \tau \propto B^{-5/3} \rho^{1/2} E_{\mathrm{flare}}^{1/3}.
\end{equation}

Assuming that $t_{\mathrm{FWHM}}$ is proportional to $\tau$, our detected flares roughly follow the $t_{\mathrm{FWHM}} \propto E^{1/3}$ relation and lie on the same power-law trend as optical flares from other studies. This suggests that similar physical processes may underlie both WLFs on solar-type stars and the short-duration, low-energy flares on TTSs.

\subsection{Flare frequency distribution}\label{subsec:FFD}

\begin{figure}[htbp]
    \centering
    \includegraphics[width=0.9\linewidth]{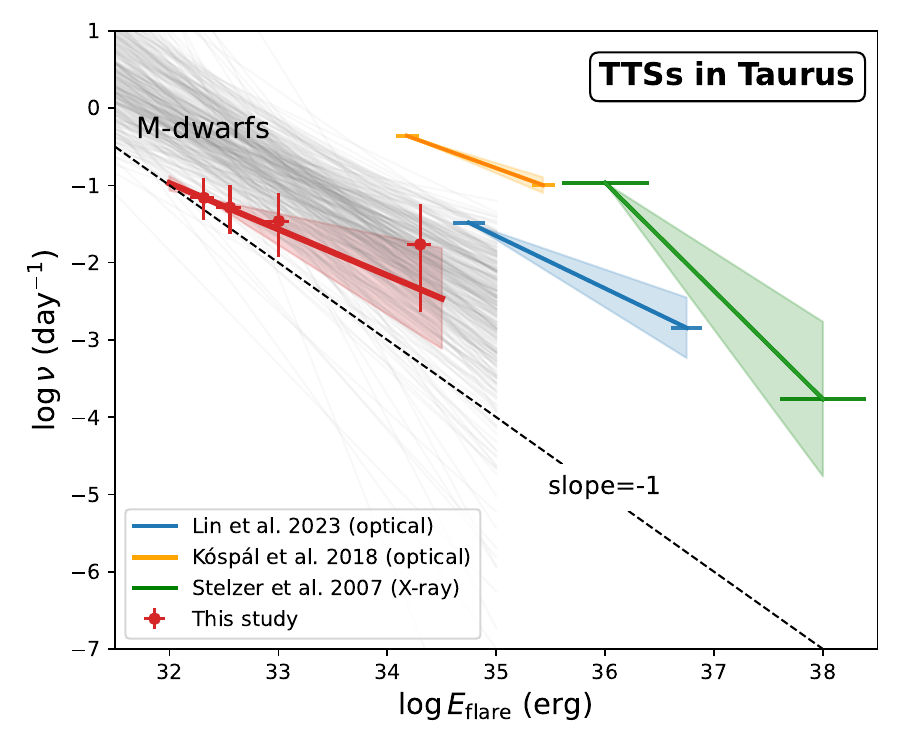}
    \caption{\raggedright Cumulative flare frequency distribution (FFD) obtained in this study (red circles and line), compared with previous literature for the Taurus region and M-type main-sequence stars. The shaded regions denote the $1\sigma$ uncertainty intervals of the corresponding power-law fits. The referenced studies and their respective sample sizes for TTSs are as follows: optical observations of three targets (BP Tau, DN Tau, and FN Tau) by \citet{Lin2023} (blue line), optical observations of a single target (DQ Tau) by \citet{Kospal2018} (orange line), X-ray observations of $\sim$120 targets by \citet{Stelzer2007} (green line), and this study based on a sample of more than 200 TTSs. The horizontal error bars indicate approximate uncertainties associated with the energy estimation or conversion. The light gray background lines represent the FFDs of M-dwarfs from \citet{Gunther2020}. The black dashed line corresponds to a reference slope of $-1$.\\
    {Alt text: Line graph.}}
    \label{fig:FFD}
\end{figure}

It is well established that solar and stellar flare frequencies follow a power-law distribution in energy \citep[e.g.,][]{Lacy1976, Shibayama2013, GF2021}:
\begin{equation}
    dN(E) = k E^{-\alpha} dE,
\end{equation}
where $dN(E)$ is the number of flares occurring within the energy range $[E, E+dE]$, $k$ is a proportionality constant, and $\alpha$ is the power-law index. By integrating this from $E_{\mathrm{flare}}$ to infinity, the cumulative flare frequency $\nu(E_{\mathrm{flare}})$ for events with energy higher than $E_{\mathrm{flare}}$ is expressed as:
\begin{equation}
    \log \nu(E_{\mathrm{flare}}) = C + \beta \log E_{\mathrm{flare}},
\end{equation}
where $\beta = -\alpha + 1$ and $C = \log (k/(\alpha - 1))$ \citep{Hawley2014, Jackman2021}. Under this formulation, a value of $\beta < -1$ (or $\alpha > 2$) implies that low-energy flares contribute dominantly to the total energy supply to the surrounding environment.

In this study, we calculated the frequency distribution in the low-energy regime ($10^{32}$ -- $10^{34}$ erg) using a sample of 218 TTSs associated with the Taurus region. Within this range, the total observation time was 1,392 hours, during which four flares were identified. This yields a flare frequency of $\nu \sim 0.068 \ \mathrm{ day}^{-1}$ for $E \gtrsim 10^{32} \mathrm{ erg}$.

Figure \ref{fig:FFD} compares our results with the flare frequencies reported in previous studies of the Taurus region, including X-ray surveys and optical observations of a limited number of targets. For a consistent comparison, the reported energies were converted to bolometric energies using the same method described in section 5.1. Our estimated frequency is generally comparable to those of previous observations covering higher energy ranges \citep{Kospal2018, Lin2023, Stelzer2007}. It is also found to be comparable to the flare frequency of M-type main-sequence stars \citep{Gunther2020} in the same energy regime.

The power-law index estimated using the maximum likelihood method \citep{Clauset2009} was $\beta = -0.60 \pm 0.30$. Due to the small sample size, the uncertainty is large, making it difficult to determine whether the slope differs significantly from $-1$. Although a larger sample is required for a statistically robust discussion, the obtained value is consistent within the uncertainties with previous optical studies, which reported $-0.51 \pm 0.11$ for one TTS (DQ Tau) by \citet{Kospal2018}, $-0.68 \pm 0.20$ for three TTSs (BP Tau, DN Tau, and FN Tau) by \citet{Lin2023}, and $-0.52 \pm 0.07$ for $\sim 100$ late-M type TTSs by \citet{Feinstein2024}\footnote{This sample is not restricted to Taurus and is therefore not included in figure \ref{fig:FFD}. Note that the quantity denoted by $\alpha$ in \citet{Feinstein2024} corresponds to $\beta$ as defined in this paper.}.

However, our detection sensitivity decreases for flares with long durations and small peak amplitudes in the low-energy regime, which may lead to an underestimate of the flare occurrence rate and introduce systematic uncertainties in the derived power-law index. Quantifying the completeness limit for flare energy is itself challenging, because it depends on various factors such as the time resolution of the light-curves, the brightness of the target stars, the observing band, and the photometric precision of the instrument. Consequently, direct comparisons between different observational setups are difficult, and the observed frequencies should be regarded as lower bounds.

\subsection{Longer decay durations of TTS flares}\label{subsec:decay}

\begin{figure*}[htbp]
    \centering
    \includegraphics[width=0.8\linewidth]{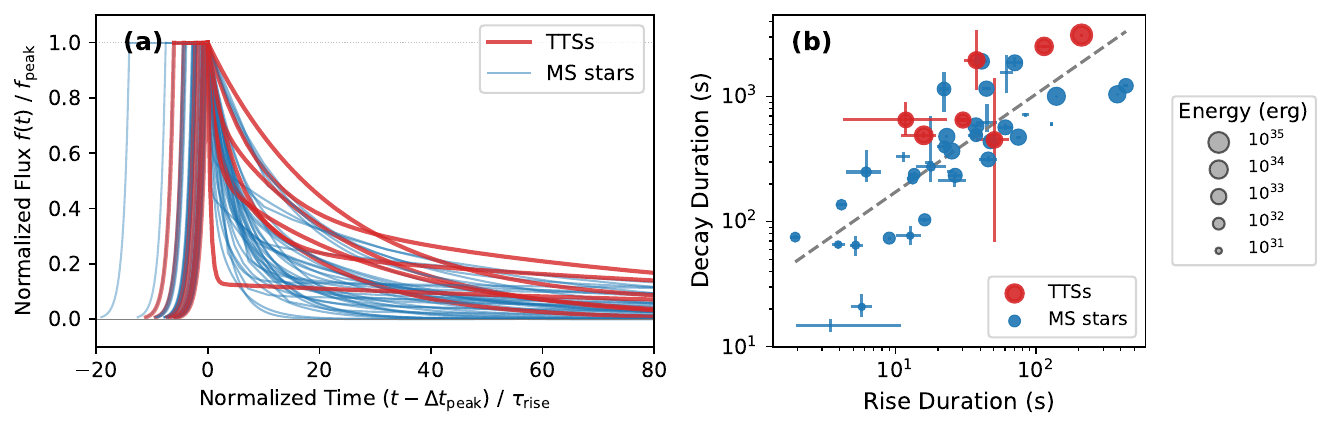}
    \caption{\raggedright (a) Normalized fitted light-curves of the flares detected in this study. The vertical axis is normalized by the peak flux ($f / f_{\mathrm{peak}}$), and the horizontal axis is normalized by the rise time constant ($\tau_{\mathrm{rise}}$), with the end of the peak set to zero. Red and blue lines represent TTSs and MS stars, respectively. (b) Comparison between the rise duration and decay duration. Red and blue circles represent TTSs and MS stars, respectively, with the symbol sizes indicating the flare energy. Both durations are defined as the time intervals during which the flux is $\ge 10\%$ of the peak amplitude.\\
    {Alt text: (a) Line graph with multiple overlapping curves. (b) Scatter plot with a legend showing energy scales by symbol sizes.}}
    \label{fig:norm_lc}
\end{figure*}

Figure \ref{fig:norm_lc} (a) compares the normalized fitted light-curves of the flares detected in this study between main-sequence stars (MS stars) and TTSs, where time is normalized by the rise time constant $\tau_{\mathrm{rise}}$ with the end of the flare peak set to zero, and the flux is normalized by the peak amplitude $f_{\mathrm{peak}}$. As a general trend, it is observed that TTSs exhibit a longer decay phase compared to MS stars. Indeed, figure \ref{fig:norm_lc} (b), which directly compares the rise and decay durations (see table \ref{tab:flare_parameters} for their definitions), clearly demonstrates that, for a given rise duration, TTS flares exhibit decay durations approximately two times longer than those of MS star flares.

\begin{figure*}[htbp]
    \centering
    \includegraphics[width=0.8\linewidth]{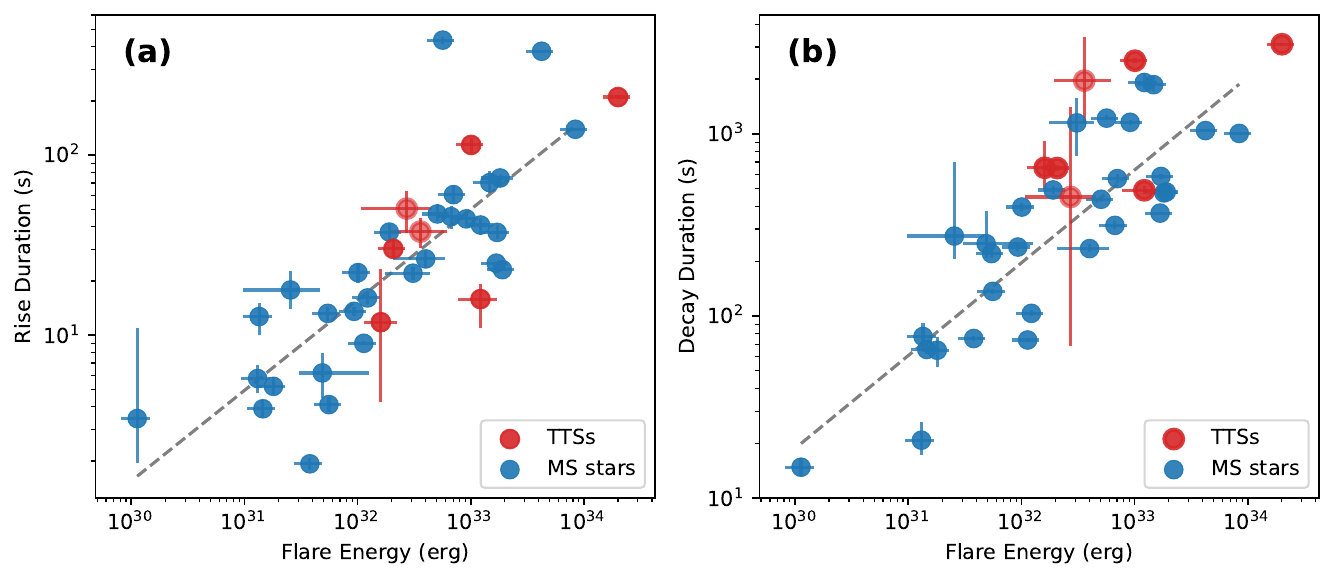}
    \caption{\raggedright Flare energy versus (a) rise duration and (b) decay duration for TTSs (red circles) and MS stars (blue circles). The dashed lines represent the best-fit power-law relations obtained for the MS stars. While the TTSs follow the MS star relation in the rise duration (a), they systematically exhibit longer durations relative to the trend of MS stars in the decay duration (b).\\
    {Alt text: Two scatter plots.}}
    \label{fig:E_vs_risedecay}
\end{figure*}

To investigate the energy dependence of this discrepancy, we compared each duration as a function of flare energy (figure \ref{fig:E_vs_risedecay}). While no significant difference was found between TTSs and MS stars in the energy--rise-duration relation, TTS decay durations were found to be systematically longer at a given flare energy. We quantified this discrepancy using residuals calculated from the MS-star energy--duration relation. While no significant offset was found for the rise duration, TTS flares exhibited a systematic positive residual for the decay duration, with an average offset of 0.37 dex (approximately a factor of 2.3). A one-sided Mann--Whitney U test \citep{MWtest} demonstrated that, at a given flare energy, the decay durations of TTS flares are significantly longer than those of MS stars ($p = 0.013$).

These results suggest the presence of a physical process in TTSs that selectively prolongs the decay duration without significantly affecting the rise timescale. In standard flare emission models, the rise time of a WLF is commonly interpreted as the timescale of chromospheric condensation induced by electron-beam injection from the reconnection site, whereas the decay time is related to the subsequent cooling timescale \citep{Kowalski2013, Kowalski2018}. Because the rise phase is an immediate response to energy deposition, we consider the rise duration to be more closely related to the characteristic timescale $\tau$ appearing in equation~(\ref{eq:energy-duration-relation}) than the decay duration. The absence of a clear separation between TTSs and MS stars in the rise duration--energy relation therefore suggests that the physical parameters governing equation~(\ref{eq:energy-duration-relation}) are similar in the two populations. Assuming comparable magnetic field strengths $B$, which is reasonable because both TTSs and MS stars typically possess magnetic fields of a few kG \citep{Yang2011, Kochukhov2021}, similar plasma densities $\rho$ in the flare-emitting region is suggested for both types of stars. Therefore, if the decay phase were governed solely by simple radiative and conductive cooling, the decay duration would also be expected to follow the same energy--duration relation in both populations. The systematically longer decay durations observed in TTS flares therefore suggest that factors other than the local plasma density contribute to the decay timescale.

One possible explanation is a difference in the large-scale coronal magnetic structures between TTSs and MS stars, which has been suggested for much energetic flares observed in X-ray. Long decay durations of X-ray flares have been statistically shown for a large number of TTS samples, and interpreted as associating with magnetic loops that are much larger than those of MS stars \citep[e.g.,][]{Getman2021}. In addition, \citet{Pandey2008, Pandey2012} associated the longer decay phases of X-ray flares observed in late-type stars and red giants in RS CVn binaries with sustained heating in arcade-like magnetic structures, where magnetic reconnection proceeds sequentially across multiple interconnected loops. In this context, the systematically longer decay durations observed in WLFs on TTSs may indicate that the influence of large-scale and complex magnetic structures, previously inferred mainly from X-ray observations, is also manifested in optical flare emission through processes such as radiative back-warming \citep{Hawley1992, Kowalski2018} and emission from post-flare loops \citep{Heinzel2018}.

This is the first observational indication that WLFs on TTSs exhibit systematically longer decay durations than those on MS stars, enabled by the high time resolution of Tomo-e Gozen. Our results suggest that high-cadence optical observations can provide new insights into the magnetic environments of young stars by probing large numbers of flares over a broad range of flare energies, complementing traditional X-ray studies. Future simultaneous optical and X-ray observations will help establish the connection between optical and coronal flare activity.

\section{ Summary }
We conducted 1-s cadence monitoring observations of more than 200 TTSs in the Taurus star-forming region using the wide-field and high-time-resolution CMOS camera Tomo-e Gozen. This high time resolution provides more reliable measurements of flare timescales and energies.

We detected a total of seven flares from six TTSs, including four objects with clear membership in the Taurus star-forming region. The detected flares span ranges of $40\ \mathrm{s} \lesssim t_{\mathrm{FWHM}} \lesssim 10^{3}\ \mathrm{s}$ and $10^{32}\ \mathrm{erg} \lesssim E_{\mathrm{flare}} \lesssim 10^{34}\ \mathrm{erg}$. Compared to flares reported in previous X-ray and optical studies, these flares lie in the short-duration, low-energy regime and broadly follow the theoretical scaling relation between optical flare duration and energy, $\tau \propto E^{1/3}$.

Using an unbiased sample of approximately 200 TTSs associated with the Taurus star-forming region and a total exposure time of about 1,400 hours, we found that flares with energies of $E_{\mathrm{flare}} \gtrsim 10^{32}\ \mathrm{erg}$ occur at least once every 10 days per star. We derived a power-law index of $\beta = -0.60 \pm 0.30$ for the cumulative flare frequency distribution in the energy range of $E_{\mathrm{flare}} \sim 10^{32}\text{--}10^{34}\ \mathrm{erg}$, consistent with previous optical studies of TTS flares. However, our detection sensitivity decreases for flares with long durations and small peak amplitudes in the low-energy regime, which may lead to an underestimate of the flare occurrence rate and introduce systematic uncertainties in the derived power-law index.

The 1-s cadence of Tomo-e Gozen enabled us to resolve the flare light-curves on second timescales and characterize their rise and decay phases separately. Compared with flares on M-type main-sequence stars with similar energies, TTS flares exhibit comparable rise times but systematically longer decay times, by a factor of $\sim 2$. These extended decay phases might reflect sustained heating from the large and complex magnetic loop structures (e.g., arcade structures) on TTSs.

These results demonstrate that high-cadence and wide-field optical observations provide a powerful approach for probing the low-energy population of WLFs on TTSs. Future observations of larger samples will further improve our understanding of magnetic activity in young stars.

\section*{Funding}
This research is partially supported by the Optical and Infrared Synergetic Telescopes for Education and Research (OISTER) program funded by the MEXT of Japan. SN also acknowledges support from the International Graduate Program for Excellence in Earth-Space Science (IGPEES) of The University of Tokyo and JST SPRING, Grant Number JPMJSP2108.

\begin{ack}
We are grateful to the anonymous referee for the careful review and constructive comments, which helped improve the quality and clarity of this manuscript. We would also like to thank members of the stellar flare community at Kyoto University for valuable discussions and continued encouragement throughout this work. We are also grateful to the members of the Hertz Stellar Object (HeSO) survey project conducted with Tomo-e Gozen for inspiring this study, and to the many contributors to the development and operation of Tomo-e Gozen. This work has made use of data from the European Space Agency (ESA) mission Gaia (\url{https://www.cosmos.esa.int/gaia}), processed by the Gaia Data Processing and Analysis Consortium (DPAC, \url{https://www.cosmos.esa.int/web/gaia/dpac/consortium}). Funding for the DPAC has been provided by national institutions, in particular the institutions participating in the Gaia Multilateral Agreement.
\end{ack}

\bibliographystyle{pasjbib}
\bibliography{references}

\end{document}